\documentclass[aps,prl,twocolumn,superscriptaddress,amsmath,amssymb,floatfix]{revtex4-2}

\usepackage[english]{babel}
\usepackage{graphicx}
\usepackage{bm}
\usepackage{booktabs}
\usepackage{hyperref}

\begin{document}

\title{Evidence for nonextensive effects in the nuclear modification factor}

\author{L. Q. Rocha}
\affiliation{Instituto de F\'{\i}sica, Universidade de S\~{a}o Paulo (USP), Rua do Mat\~{a}o 1371, 05508-090 S\~{a}o Paulo, Brazil}

\author{T. Bhattacharyya}
\affiliation{Institute of Physics, Jan Kochanowski University, 25-406 Kielce, Poland}

\author{M. Rybczy\'{n}ski}
\affiliation{Institute of Physics, Jan Kochanowski University, 25-406 Kielce, Poland}

\author{G. Wilk}
\affiliation{National Centre for Nuclear Research, Pasteura 7, 02-093 Warsaw, Poland}

\author{Z. W\l{}odarczyk}
\affiliation{Institute of Physics, Jan Kochanowski University, 25-406 Kielce, Poland}

\author{A. Deppman}
\email{deppman@usp.br}
\affiliation{Instituto de F\'{\i}sica, Universidade de S\~{a}o Paulo (USP), Rua do Mat\~{a}o 1371, 05508-090 S\~{a}o Paulo, Brazil}
\affiliation{Institute of Physics, Jan Kochanowski University, 25-406 Kielce, Poland}

\date{\today}

\begin{abstract}
Whether Tsallis distributions observed in high-energy particle spectra reflect a genuine non-extensive dynamical mechanism or merely serve as an empirical fitting formula remains a central question in strong-interaction phenomenology. Here we resolve this question in relativistic heavy-ion collisions by isolating the non-extensive multiplicity damping embedded in the overall normalisation prefactor $C(\varepsilon, T_{AA})$ of the nuclear modification factor $R_{AA}(p_T)$. Combining thermofractal multiplicity scaling with a closed-form characteristic solution of a relativistically covariant Plastino--Plastino equation in rapidity space, we confront ALICE charged-particle $R_{AA}$ data in PbPb ($\sqrt{s_{NN}} = 2.76$ and $5.02\,\mathrm{TeV}$) and XeXe ($\sqrt{s_{NN}} = 5.44\,\mathrm{TeV}$) collisions across 27 centrality classes up to $p_T \approx 30\,\mathrm{GeV}/c$. Relative to the non-relativistic PPE, this rapidity space formulation removes artificial high-$p_T$ drag caused by small velocity approximations, determining the onset of medium transparency above $p_T \sim 12\text{--}15\,\mathrm{GeV}/c$ in central collisions while reducing the number of free parameters. This stabilisation reveals a universal power-law scaling $C \propto N_{\rm part}^{-d}$ governed by the independent $pp$ thermofractal dimension $d = 0.69$, providing direct evidence that non-extensive dynamics governs the soft bulk as well as intermediate-$p_T$ transport.
\end{abstract}


\maketitle

Transverse momentum ($p_T$) spectra of hadrons produced in high-energy collisions exhibit power-law tails that depart markedly from standard Boltzmann--Gibbs exponential behaviour~\cite{Wong2015}. While Tsallis non-extensive statistics~\cite{tsallis_book} describes these spectra across many orders of magnitude with a single entropic index $q$ and effective temperature $T$~\cite{CleymansAndWorku,Biro2017,physics4020044}, a long-standing debate persists regarding its physical origin. Two-component models view the Tsallis distribution as an empirical interpolation stitching together a locally thermalised Boltzmann soft core ($p_T \lesssim 2\text{--}3\,\mathrm{GeV}/c$) distorted by radial flow~\cite{Schnedermann1993} and a perturbative QCD (pQCD) hard tail, whereas superstatistical, thermofractal, and non-extensive kinetic theories attribute the entire spectral shape to temperature fluctuations and self-similar, multiscale correlations inherent to strongly interacting matter~\cite{BeckCohen2003,Thermofractal,Deppman2023,Baptista2025}.

In ultrarelativistic heavy-ion collisions, the nuclear modification factor,
\begin{equation}
R_{AA}(p_T, y_L, \varepsilon) = \frac{1}{\langle N_{\rm coll}(\varepsilon) \rangle} \, \frac{d^2N_{AA}/dp_T\,dy_L}{d^2N_{pp}/dp_T\,dy_L} \,,
\label{eq:RAAdef}
\end{equation}
provides a stringent probe of non-extensive dynamics across both the soft bulk and hard tails, where $y_L$ is the longitudinal rapidity, $\varepsilon \in [0, 1]$ is the centrality fraction, and $\langle N_{\rm coll}(\varepsilon) \rangle$ is the mean number of binary nucleon--nucleon collisions. Because $R_{AA}$ divides the nucleus--nucleus ($AA$) yield by $\langle N_{\rm coll}\rangle$ times the proton--proton ($pp$) yield, any departure from extensive multiplicity scaling appears directly in its overall normalisation prefactor $C(\varepsilon, T_{AA})$, whereas medium-induced parton energy loss~\cite{Bjorken1982,BDMPS1997,GLV2001,MehtarTani2013} and collective flow govern its $p_T$ modulation~\cite{harris2024qgp,Altmann2025}. Previously, our group modelled $R_{AA}(p_T)$ using a non-relativistic Plastino--Plastino equation (PPE)~\cite{PlastinoPlastino1995,Lima2001,BiroMolnar2012,Baptista2025}, which distorted the high-$p_T$ tail in central collisions and induced strong parameter correlations between drag and normalisation that obscured the scaling of $C$.

In this Letter, we show how formulating parton transport via a relativistically covariant PPE in rapidity space~\cite{cordoba2025relativistic,CompanionPaper} removes this high-$p_T$ kinematic bias and cleanly exposes the thermofractal scaling $C \propto N_{\rm part}^{-d}$ across 27 centrality classes in ALICE PbPb ($\sqrt{s_{NN}} = 2.76$ and $5.02\,\mathrm{TeV}$)~\cite{ALICE2018,Abelev2013,Aamodt2011,ALICE_PbPb5020_cent} and XeXe ($\sqrt{s_{NN}} = 5.44\,\mathrm{TeV}$)~\cite{ALICE_XeXe_RAA,ALICE_XeXe_cent} collisions at the LHC.

In both $pp$ and $AA$ collisions, the double-differential yield in transverse and longitudinal rapidity factorises into a total multiplicity and a normalised transverse-rapidity probability density $f(y_T; T)$, where $y_T = \operatorname{arcsinh}(p_T/m)$ is evaluated at the dominant pion mass $m = m_\pi = 0.1396\,\mathrm{GeV}$ ($m_T = m\cosh y_T$):
\begin{equation}
\frac{d^2N_{pp}}{dy_T\,dy_L} = N_{pp}\,f(y_T; T_{pp}) \,,  ~~~~~\frac{d^2N_{AA}}{dy_T\,dy_L} = N_{AA}(\varepsilon)\,f_{AA}(y_T; T_{AA}) \,.
\label{eq:yield_factorised}
\end{equation}
The baseline $pp$ density is the normalised Tsallis distribution~\cite{CleymansAndWorku,physics4020044}
\begin{equation}
 \begin{split}
f(y_T; T) = C_n(T)\, & \frac{m\cosh y_T \cosh y_L}{(2\pi)^3} \\& \times e_q^q\!\left(\frac{m\cosh y_T \cosh y_L - \mu}{T}\right) \,,
\label{eq:tsallis_f}
 \end{split}
\end{equation}
where $e_q(x) \equiv [1 + (q-1)x]^{-1/(q-1)}$ is the Tsallis $q$-exponential, $\mu$ is the chemical potential, and $C_n(T)$ enforces $\int f(y_T; T)\,dy_T\,dy_L = 1$ (scaling as $C_n(T) \propto T^{-1}$ for $\mu = 0$ at midrapidity $y_L = 0$)~\cite{CompanionPaper}.

Within the thermofractal theory of strong interactions~\cite{Thermofractal}, self-similar energy-momentum fluctuations across hierarchical scales damp the total hadron multiplicity relative to an extensive system: rather than growing linearly with the total energy $E_{AA}$ deposited in the collision, the multiplicity scales as a fractional power,
\begin{equation}
N_{AA}(\varepsilon) \propto E_{AA}(\varepsilon)^{1-d} \,,
\label{eq:thermofractal_N}
\end{equation}
where $d = 0.69$ is the thermofractal dimension determined independently from $pp$ spectra~\cite{Thermofractal}. Relating the deposited energy $E_{AA}(\varepsilon) = k^* N_{\rm part}(\varepsilon)\sqrt{s_{NN}}$ and the number of binary collisions $\langle N_{\rm coll}(\varepsilon) \rangle = \overline{k}\,N_{\rm part}(\varepsilon)$ to the number of participating nucleons $N_{\rm part}(\varepsilon)$ (with system-dependent geometric constants $k^*$ and $\overline{k}$, and $N_{pp} = (k^*\sqrt{s_{pp}})^{1-d}$), the multiplicity-to-collision ratio entering Eq.~(\ref{eq:RAAdef}) acquires a non-trivial power-law suppression:
\begin{equation}
\frac{N_{AA}(\varepsilon)}{\langle N_{\rm coll}(\varepsilon) \rangle N_{pp}} = \kappa_0 \left(\frac{\sqrt{s_{NN}}}{\sqrt{s_{pp}}}\right)^{1-d} N_{\rm part}(\varepsilon)^{-d} \,,
\label{eq:N_ratio}
\end{equation}
where $\kappa_0 \equiv (k^*)^{-d}/\overline{k}$. To account for the smooth fall-off of nuclear density in the diffuse nuclear periphery relative to a sharp-sphere overlap geometry, we parameterise $N_{\rm part}(\varepsilon)$ for nuclei of mass number $N_A$ as
\begin{equation}
N_{\rm part}(\varepsilon) = (1-\varepsilon)(N_A - 1) + 1 - \delta \,,
\label{eq:Npart_eps}
\end{equation}
where $\delta > 0$ captures peripheral nucleon depletion~\cite{CompanionPaper}.

\begin{figure}[t]
\centering
\includegraphics[width=0.92\columnwidth]{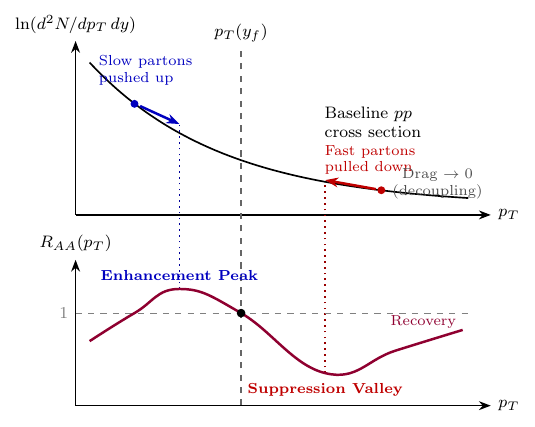}
\caption{Schematic illustration of the rapidity-space transport mechanism. Top: Partons slower than the collective expansion rapidity $y_u$ ($p_T < p_T(y_u)$) are accelerated toward $y_u$, whereas faster partons ($p_T > p_T(y_u)$) experience drag before decoupling at large $p_T$. Bottom: Resulting three-region structure of $R_{AA}(p_T)$ showing the low-$p_T$ enhancement peak, intermediate-$p_T$ suppression valley, and high-$p_T$ recovery.}
\label{fig:mechanism}
\end{figure}

To isolate Eq.~(\ref{eq:N_ratio}) cleanly from experimental $R_{AA}(p_T)$ spectra, the medium-modified rapidity distribution $f_{AA}(y_T; T_{AA})$ must accurately describe the $p_T$ shape up to high $p_T$ without distorting the overall normalisation. We obtain $f_{AA}(y_T; T_{AA})$ from the covariant relativistic PPE derived from the relativistic Boltzmann equation with non-local $q$-product correlations~\cite{CercignaniKremer2002,chacon2007fokker,Deppman2023,cordoba2025relativistic,CompanionPaper}, $p^\alpha \partial_\alpha f = -\partial_\alpha(A^\alpha f - \partial_\beta(D^{\alpha\beta} f^{2-q}))$. For an azimuthally isotropic, radially expanding fireball at midrapidity ($y_L = 0$) in the drag-dominated regime ($D_{TT} \approx 0$), passing to the azimuthally integrated radial rapidity density $h(\tau, y_T) \equiv 2\pi p_T p^0 f$ and comoving proper time $\tau$ cancels all geometric prefactors and yields the continuity equation $\partial_\tau h + \partial_{y_T}(\mathcal{A}(y_T)h) = 0$~\cite{CompanionPaper}. Adopting a linear restoring drift toward the collective medium rapidity $y_u = \operatorname{arctanh} u$,
\begin{equation}
 \begin{split}
& \mathcal{A}(y_T) = -\gamma(y_T)\,(y_T - y_u)\,, \\& \gamma(y_T) = A_0 e_q^q\!\left( \frac{|y_T - y_u|}{\lambda} \right) ,
\label{eq:drift}
\end{split}
\end{equation}
with relaxation rate $A_0 > 0$ and dimensionless rapidity width $\lambda$, integrating the characteristic trajectories up to freeze-out proper time $\tau_f$ ($a \equiv A_0\tau_f$) maps the initial transverse rapidity $y_T^o$ to the observed value $y_T$ via
\begin{equation}
y_T^o(y_T) - y_u = (y_T - y_u)\exp\!\left[ a e_q^q\!\left( \frac{|y_T - y_u|}{\lambda} \right) \right] \,.
\label{eq:eff_shift}
\end{equation}
The dynamical effects are schematically depicted in Fig.~\ref{fig:mechanism}. The medium distorts the original parton momentum by accelerating slow partons ($y_T < y_u$, left arrow) and decelerating fast partons ($y_T > y_u$). The overall effect is to attract the parton momenta toward the fixed point $y_T=y_u$, which corresponds to the bulk rapidity. Since the baseline cross section is monotonically decreasing across the relevant rapidity range, the dynamical effects produce the intermediate-$p_T$ enhancement peak and the suppression valley in the differential yield. The rapidity shift decreases exponentially, and at large $p_T$ ($p_T \sim 30\,\mathrm{GeV}/c$, where $|y_T - y_u| \gg \lambda$) we have $y_T^o \to y_T$ at high $p_T$.

Superposing characteristic propagators over a Tsallis initial density gives $f_{AA}(y_T; T_{AA}) = J_{y_T}(y_T)\,f(y_T^o(y_T); T_{AA})$, where $J_{y_T} = |\partial y_T^o/\partial y_T|$. Substituting Eqs.~(\ref{eq:yield_factorised})--(\ref{eq:Npart_eps}) and (\ref{eq:eff_shift}) into Eq.~(\ref{eq:RAAdef}) yields the closed-form nuclear modification factor:
\begin{equation}
R_{AA}(p_T, y_L, \varepsilon) = C(\varepsilon, T_{AA}) \, \frac{\cosh\bigl(y_T^o(y_T)\bigr)}{\cosh y_T} \, \frac{e_q^q(\chi_{AA})}{e_q^q(\chi_{pp})} \,,
\label{eq:RAA_closed}
\end{equation}
where $\chi_{AA} \equiv [m\cosh\bigl(y_T^o(y_T)\bigr)\cosh y_L - \mu]/T_{AA}$ and $\chi_{pp} \equiv [m\cosh y_T \cosh y_L - \mu]/T_{pp}$.

Apart from a narrow region around $y_u$, $J_{y_T} \approx 1$. For $y_T \sim y_u$, $J_{y_T}$ changes from $\sim 0.96$ to $\sim 1.45$. The effects of this sharp change are partially compensated by the diffusion, which becomes comparable to the drift in this range. As we set $B=0$ because of its negligible overall effect, we assume $J_{y_T} = 1$ for the entire rapidity range. The effects of this approximation appear in the fits as small deviations from the data points when $y_T \approx y_u$. The simultaneous inclusion of a variable $J_{y_T}$ and $B \ne 0$ would require numerical calculations. The parameters $u$ and $\lambda$ are slightly affected by this approximation, and the fact that these parameters show a smooth behaviour across 27 datasets is indicative that the approximation does not affect our analysis~\cite{CompanionPaper}.

Setting $J_{y_T} \approx 1$ (absorbing smooth Jacobian variations into the effective parameters and avoiding artificial pure-advection bunching near $y_u$ in the absence of explicit diffusion) and $\mu = 0$ at equal collision energies $\sqrt{s_{NN}} = \sqrt{s_{pp}}$, the normalisation ratio $C_n(T_{AA})/C_n(T_{pp})$ reduces to $T_{pp}/T_{AA}$, giving the explicit thermofractal prefactor
\begin{equation}
C(\varepsilon, T_{AA}) = \kappa_0 \left(\frac{T_{pp}}{T_{AA}}\right) \bigl[(1-\varepsilon)(N_A - 1) + 1 - \delta\bigr]^{-d} \,.
\label{eq:C_scaling}
\end{equation}
Because $y_T^o(y_T) \to y_T$ exponentially for $|y_T - y_u| \gg \lambda$, the spectral ratio in Eq.~(\ref{eq:RAA_closed}) decouples from the drag opacity $a$ at high $p_T$, allowing $C(\varepsilon, T_{AA})$ to be extracted without kinematic bias. In Eq.~(\ref{eq:C_scaling}), the effective freeze-out temperature $T_{AA}(\varepsilon)$ follows a core--corona centrality profile~\cite{CompanionPaper},
\begin{equation}
T_{AA}(\varepsilon) = T_{pp} + (1-\varepsilon)^\gamma \bigl[\Delta T_c - \kappa (1-\varepsilon)\bigr] \,,
\label{eq:TAA_cc}
\end{equation}
where a QGP core fraction $(1-\varepsilon)^\gamma$ ($\gamma \approx 1.34\text{--}1.42$) raises the effective temperature by $\Delta T_c$, while prolonged hydrodynamic expansion cooling ($-\kappa(1-\varepsilon)$) in the largest, ultra-central fireballs lowers the freeze-out temperature prior to hadronisation.

\begin{figure}[t]
\centering
\includegraphics[width=0.88\columnwidth]{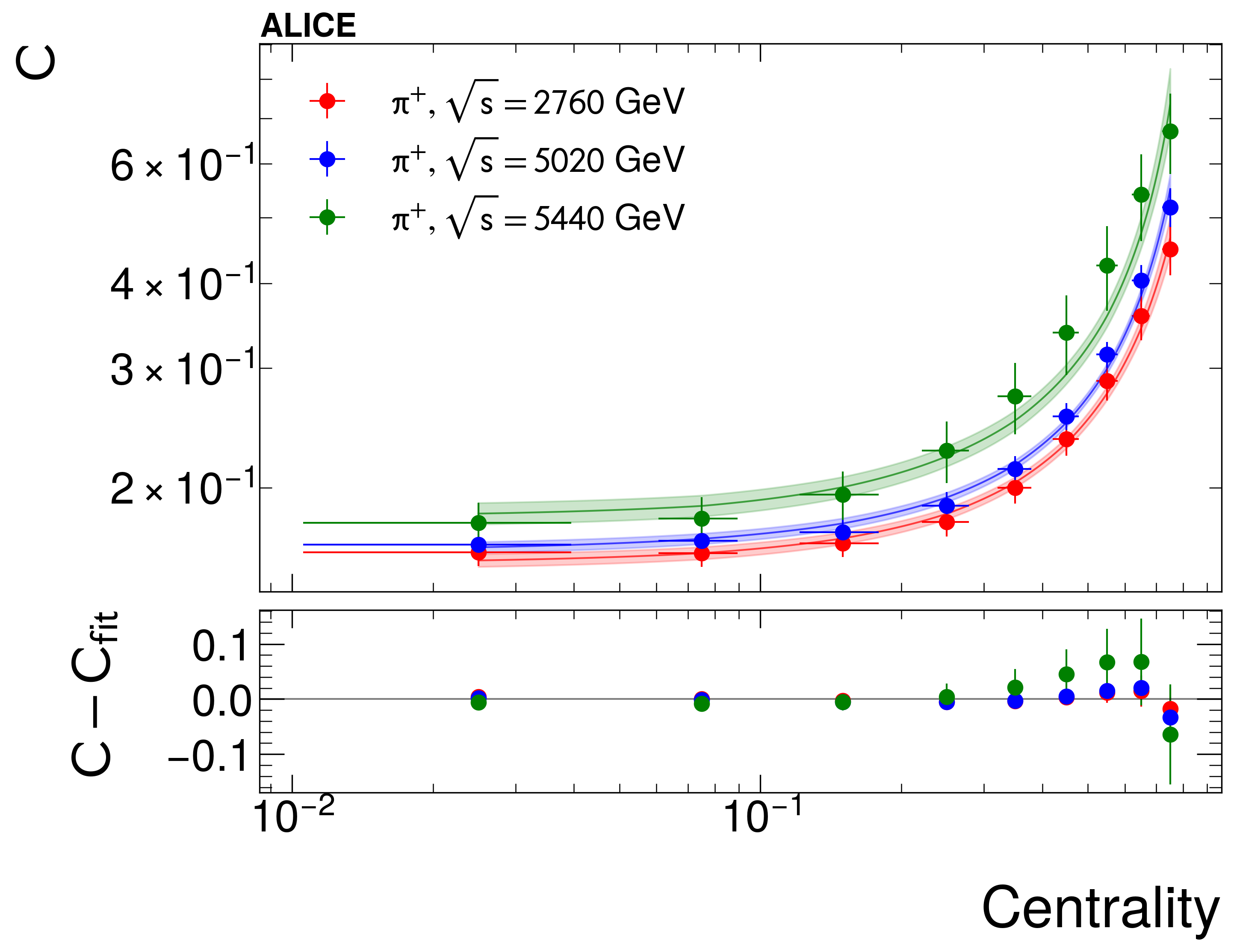}
\caption{Centrality dependence of the extracted normalisation prefactor $C(\varepsilon, T_{AA})$ across all three ALICE datasets~\cite{ALICE2018,ALICE_XeXe_RAA}, fitted with the thermofractal scaling relation of Eq.~(\ref{eq:C_scaling}) at fixed $d = 0.69$.}
\label{fig:C_scaling}
\end{figure}

\begin{table}[b]
\centering
\caption{Best-fit parameters $\kappa_0$ and $\delta$ from fitting Eq.~(\ref{eq:C_scaling}) to the extracted normalisation prefactors $C$ in Fig.~\ref{fig:C_scaling}, with $d = 0.69$, $N_A^{\rm Pb} = 208$, and $N_A^{\rm Xe} = 129$ held fixed.}
\label{tab:C_fits}
\begin{tabular}{ccccc}
\toprule
$\sqrt{s_{NN}}$ (GeV) & $\kappa_0$ & $\delta$ & $N_A$ & $\chi^2/\mathrm{NDF}$ \\
\midrule
2760 (Pb--Pb) & $6.45 \pm 0.24$ & $11.4 \pm 5.7$ & 208 & 1.92/7 \\
  5020 (Pb--Pb) & $6.46 \pm 0.18$ & $20.3 \pm 3.2$ & 208 & 4.36/7 \\
  5440 (Xe--Xe) & $5.15 \pm 0.25$ & $17.5 \pm 3.1$ & 129 & 4.52/7 \\

\bottomrule
\end{tabular}
\end{table}

Eliminating the high-$p_T$ kinematic distortion decouples $C$ from the drag parameters and reveals a striking regularity. As shown in Fig.~\ref{fig:C_scaling} and Table~\ref{tab:C_fits}, the extracted values of $C(\varepsilon)$ follow the thermofractal power-law scaling of Eq.~(\ref{eq:C_scaling}) accurately across more than an order of magnitude in $N_{\rm part}$ and across both nuclear species ($\chi^2/\mathrm{NDF} \approx 0.27\text{--}0.65$) with the exponent fixed at the independent $pp$ value $d = 0.69$. The proportionality constant $\kappa_0 \approx 6.45\text{--}6.46$ is invariant between the two PbPb collision energies and scales down to $5.15 \pm 0.25$ in the smaller XeXe system, while the positive surface offset $\delta$ reflects smooth nucleon-density depletion in the diffuse nuclear periphery relative to a sharp-sphere geometry.

Because total particle multiplicity is dominated by soft hadrons, recovering the independent thermofractal dimension $d = 0.69$ in $C(\varepsilon)$, together with a continuous description of $R_{AA}(p_T)$ from $p_T \approx 0$ up to $30\,\mathrm{GeV}/c$ without invoking an arbitrary soft--hard matching scale, provides direct phenomenological evidence that self-similar, non-extensive dynamics governs the soft bulk as well rather than acting merely as an empirical fit to hard tails. Above $p_T \approx 30\,\mathrm{GeV}/c$, the experimental $R_{AA}$ rises toward unity~\cite{ALICE2018,ALICE_XeXe_RAA,CMS_PbPb2760_RAA,CMS_PbPb5020_RAA,CMS_XeXe_RAA}, marking the onset of medium transparency and perturbative jet-quenching dynamics reserved for future work. Full kinetic derivations, global centrality plots, and complete parameter tables across all 27 centrality bins are presented in a companion paper~\cite{CompanionPaper}.

\bibliographystyle{apsrev4-2}
\bibliography{RRAA-Letter}

\end{document}